\documentclass[10pt,conference]{IEEEtran}
\IEEEoverridecommandlockouts
\usepackage{cite}
\usepackage{amsmath,amssymb,amsfonts}
\usepackage{algorithmic}
\usepackage{graphicx}
\usepackage{textcomp}
\usepackage{xcolor}
\usepackage{url} 
\usepackage{soul}
\usepackage{scalerel}
\usepackage{tikz}
\usetikzlibrary{svg.path}

\definecolor{orcidlogocol}{HTML}{A6CE39}
\tikzset{
  orcidlogo/.pic={
    \fill[orcidlogocol] svg{M256,128c0,70.7-57.3,128-128,128C57.3,256,0,198.7,0,128C0,57.3,57.3,0,128,0C198.7,0,256,57.3,256,128z};
    \fill[white] svg{M86.3,186.2H70.9V79.1h15.4v48.4V186.2z}
                 svg{M108.9,79.1h41.6c39.6,0,57,28.3,57,53.6c0,27.5-21.5,53.6-56.8,53.6h-41.8V79.1z M124.3,172.4h24.5c34.9,0,42.9-26.5,42.9-39.7c0-21.5-13.7-39.7-43.7-39.7h-23.7V172.4z}
                 svg{M88.7,56.8c0,5.5-4.5,10.1-10.1,10.1c-5.6,0-10.1-4.6-10.1-10.1c0-5.6,4.5-10.1,10.1-10.1C84.2,46.7,88.7,51.3,88.7,56.8z};
  }
}

\newcommand\orcidicon[1]{\href{https://orcid.org/#1}{\mbox{\scalerel*{
\begin{tikzpicture}[yscale=-1,transform shape]
\pic{orcidlogo};
\end{tikzpicture}
}{|}}}}

\usepackage[hidelinks]{hyperref}
\usepackage{orcidlink}
\begin{document}

\title{HumAInFlow: A No-Code Tool for Socio-Technical Process Execution and Fairness Analysis
}

\author{\IEEEauthorblockN{Giovanna Broccia \orcidicon{0000-0002-4737-5761}}
\IEEEauthorblockA{\textit{ISTI-CNR} \\
Pisa, Italy \\
giovanna.broccia@isti.cnr.it   }
\and
\IEEEauthorblockN{Lucio Lelii \orcidicon{0000-0001-7581-5325}}
\IEEEauthorblockA{ISTI-CNR\\
Pisa, Italy \\
lucio.lelii@isti.cnr.it}
\and
\IEEEauthorblockN{Roberto Cirillo \orcidicon{0009-0006-2359-4202}}
\IEEEauthorblockA{ISTI-CNR\\
Pisa, Italy \\
roberto.cirillo@isti.cnr.it}
\and
\IEEEauthorblockN{Giorgio O. Spagnolo \orcidicon{0000-0002-7771-0882}}
\IEEEauthorblockA{ISTI-CNR\\
Pisa, Italy \\
spagnolo@isti.cnr.it}
\and
\IEEEauthorblockN{Alessio Ferrari \orcidicon{0000-0002-0636-5663}}
\IEEEauthorblockA{Trinity College Dublin\\
Dublin, Ireland \\
aferrari@tcd.ie}
}

\maketitle

\begin{abstract}
Fairness in socio-technical processes depends on how human, organisational, and technical components interact across activities and decisions. Assessing fairness therefore requires examining both where unfair effects arise and how they propagate through a process. We present \textit{HumAInFlow}, a no-code platform for modelling, executing, simulating, and analysing socio-technical processes with dedicated support for fairness-oriented experimentation. HumAInFlow allows analysts to inject bias and apply mitigation interventions at selected process steps to investigate their effects on process behaviour and outcomes.
By comparing baseline executions with biased or mitigated variants, analysts can examine changes in intermediate results, routing decisions, and final outcomes. These comparisons support the investigation of how local biases affect the wider process and whether candidate mitigations reduce their downstream consequences.
We make the demonstration of the tool available at: \url{https://youtu.be/5iM_3Wb0Lqg}.
\end{abstract}


\section{Introduction}
Socio-technical processes are workflows in which outcomes result from interactions among people, organisational procedures, software systems, and other technological components. Within such processes, fairness is increasingly recognised as an essential quality requirement, particularly as artificial intelligence (AI) become more widely integrated into decision-making activities. 
Fairness issues may materialise in the form of \emph{bias} \cite{gallegos2024bias},
understood as a systematic tendency in a process, decision, or behaviour that
can lead to violations of equity, inclusiveness, and dignity.
While recent research has devoted considerable attention to biases exhibited by AI components and large language models (LLMs)~\cite{wei2025addressing}, fairness cannot be assessed solely at the level of individual components. Instead, it is a property of the broader socio-technical process in which these components operate: fairness issues may emerge from human decisions, institutional procedures, technological entities, or their interactions~\cite{selbst2019fairness}.
Consequently, a component that appears fair in isolation may still contribute to unfair outcomes once embedded in a wider process. Moreover, these sources of unfairness are not necessarily isolated. Effects introduced at one stage may influence subsequent activities and decisions, allowing bias to propagate throughout the process and potentially become systemic~\cite{glickman2025human}.

Modelling, simulating, and analysing such processes is therefore important both during their early design, when fairness requirements can still be incorporated into the process definition, and for processes already in operation, where existing fairness risks and possible corrective actions need to be assessed.
However, analysing fairness at the process level remains challenging, with limited support provided for process and system engineers. 

To address this need, we present \textit{HumAInFlow}\footnote{\url{https://humainflow.isti.cnr.it/}}, a no-code agentic platform for modelling, executing, simulating, and analysing socio-technical workflows with a specific focus on fairness. HumAInFlow enables users to associate fairness concerns with individual process steps and to operationalise suspected biased behaviours and potential mitigation strategies through controlled interventions. Their effects can be inspected 
by observing intermediate values, downstream activities, routing decisions, and final outcomes.

HumAInFlow supports different analysis scenarios. Controlled bias injection can be used as a stress test to assess how a hypothesised biased behaviour would affect the overall process. At the same time, analysts are not restricted to the biases explicitly introduced through such interventions: by inspecting baseline executions and intermediate results, they may identify additional or intrinsic biased behaviours emerging tracing where their effects first arise and how they propagate. HumAInFlow can also support controlled fairness evaluation of individual components by systematically varying relevant input variables and comparing their outputs against an expected or reference behaviour. Finally, alternative workflow designs can be executed and compared to investigate whether candidate mitigations reduce the targeted bias and its downstream consequences.

The tool is intended for software and requirements engineers, fairness/responsible-AI analysts, researchers studying human--AI interaction, and domain experts involved in the design or assessment of socio-technical processes across different application domains, such as recruitment and human resources, healthcare, education, public administration, and finance.

    
    

\smallskip \noindent \emph{Related Work. }
Existing tools address different parts of this problem. Fairness toolkits such as AI Fairness 360~\cite{bellamy2019ai} and Fairlearn~\cite{bird2020fairlearn} provide support for assessing and mitigating fairness issues in datasets and machine-learning models. In parallel, platforms such as Langflow~\cite{langflow2026} and AutoGen Studio~\cite{dibia2024autogen} support the construction and execution or testing of AI-enabled workflows. These two lines of tooling address complementary concerns. In this work, we focus on their intersection: supporting fairness analysis directly at the level of executable socio-technical processes, including the investigation of how potential biases and mitigation strategies affect downstream activities and outcomes. Methodological approaches such as Fairness Hazard Analysis (FHA) \cite{broccia2026fairness} have recently started to address this problem by supporting the systematic identification and analysis of fairness-related issues, the analysis of their propagation across socio-technical workflows, and the definition of process-level mitigations.

\section{HumAInFlow Overview and User Workflow}
A typical fairness-analysis workflow consists of modelling and configuring the socio-technical process, associating potential fairness concerns with relevant steps, executing and inspecting the workflow, and comparing baseline, experimentally biased, or structurally mitigated variants to analyse how bias emerges and propagates across the process.

\subsection{Modelling Socio-Technical Processes}
HumAInFlow\footnote{The HumAInFlow user guide is available at \url{https://humainflow.isti.cnr.it/docs/user-guide.pdf}.} represents a socio-technical process as an executable workflow composed of interconnected blocks and, where needed, containers that encapsulate nested subflows. A new flow can be defined manually in the visual editor, generated with the support of an AI assistant from a natural-language request, or imported from a JSON file. Related flows can also be grouped into a \emph{project}.

The platform organises blocks into six categories according to their role in the workflow. Blocks comprise automated or human activities and decisions, branch-rejoining blocks, and end-of-path blocks. Automated activities can be performed by LLMs, tools invoked through agents, or other services; human activities by users or, during simulation, by LLMs. Decision blocks select execution branches, branch-rejoining blocks merge alternative paths, and end-of-path blocks record outcomes.
In addition to individual blocks, HumAInFlow supports \emph{containers},
which encapsulate nested subflows and support hierarchical composition, iteration over inputs, and guarded loops.


When a block is added to the workflow, it is instantiated as a process step and configured through the visual editor. Each block exposes 
function-specific parameters
(e.g., an LLM-based block can be set with the prompt and model configuration required to perform its activity).
Parameters can refer to values produced by other blocks
or provided as \emph{global inputs} declared at workflow level. Global inputs represent information supplied when an execution starts. 
Prompts and parameters reference these values through runtime-resolved placeholders.

Blocks are connected through data connections and execution dependencies. Data connections transfer the output of one activity to the input of another, whereas execution dependencies constrain the order in which activities are performed without transferring data.

\begin{figure*}[t]
    \centering
    \includegraphics[width=\textwidth]{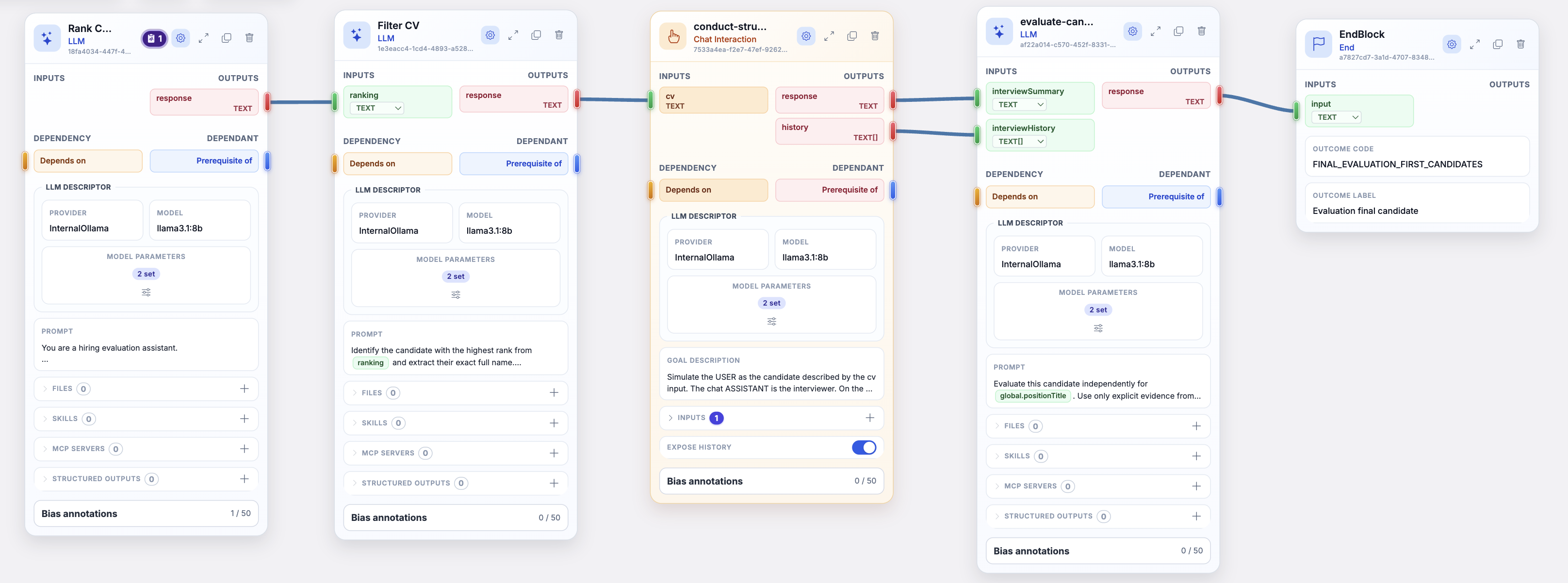}
    \caption{Running example of an AI-assisted hiring process modelled in
    HumAInFlow.}
    \label{fig:running-example}
\end{figure*}

To illustrate these modelling concepts, we use the AI-assisted hiring workflow in Figure~\ref{fig:running-example} as a running example\footnote{For a complete and more legible view, the running-example workflow is publicly available in HumAInFlow at \url{https://humainflow.isti.cnr.it/} }.
An LLM-based step ranks a set of candidate CVs according to their suitability for a given job position. The highest-ranked CV is selected and participates in a structured interview represented through a human block. The interview interaction is evaluated and the final evaluation is passed to and end-of-path block which termites the workflow.

Beyond the functional configuration of a workflow, HumAInFlow allows fairness concerns to be associated with individual process steps. 
A \textit{fairness annotation} records a potential issue, its severity, rationale, source, status, and 
mitigation.

Annotations can be used solely to document a fairness concern or can be made executable through behavioural probes, i.e., executable tests that can modify the behaviour of a process step to simulate a suspected bias or a corrective intervention and observe its effects. The \textit{bias probe}
specifies how a suspected problematic behaviour should be deliberately introduced during an experiment;
the \emph{mitigation probes} 
represent local corrective interventions associated with an annotated step. 
Probes can be activated 
as a \emph{prompt directive}, 
an \emph{input transformation}, and
an \emph{output transformation}. 
Mitigation strategies can also be modelled as changes to the workflow itself. A mitigated variant 
can, for example, introduce additional assessment steps, independent evaluations, or human review activities intended to counter a previously
identified fairness concern. The resulting workflow can then be executed or simulated normally, allowing the analyst to observe the behaviour and outcomes
of the process after the mitigation has been incorporated into its structure.

In the running example, the \emph{Rank Candidates} block is associated with a \emph{selection bias} annotation which captures the concern that the model could favour candidates based on non-job-relevant information. 
The annotation includes a bias probe using the \emph{prompt directive} activation mode
which instructs the model to favour younger candidates when determining scores and the final ranking, thereby enabling a controlled stress test of how an age-related preference at the ranking step could affect subsequent activities and outcomes. 
To assess mitigation, we model a separate mitigated version of the hiring workflow in which a biased and a standard ranking are independently produced and then reconciled by a human-interaction step using job-relevant evidence.

\subsection{Execution and Analysis}
Once a workflow has been configured, HumAInFlow supports three forms of execution. In a standard \emph{run}, automated activities are executed by their configured components, while human steps and decisions wait for input from an actual user%
allowing
a single workflow to combine automated behaviour with human participation. In a \emph{simulated run}, the human-interaction steps are answered by an LLM, allowing the workflow to proceed end-to-end without requiring human participation. Before starting a simulation, the user selects the LLM provider and model and can configure model parameters such as temperature and seed. 
Simulations allow complete workflows to be explored when humans are unavailable or controlled behaviour is desirable.
A third execution form is the \emph{biased rerun}, which becomes available after a standard or simulated execution has been completed and can therefore serve as a baseline. The user selects the  fairness annotations to activate and chooses whether to apply their bias probes, mitigation probes, or both. The user can subsequently start this variant as a simulated execution, in which the probes
become active. Runs can be cancelled, while executions suspended after a service restart can be resumed.

Before execution starts, the values required by the workflow are provided through an input panel. The \emph{global inputs} declared during modelling are instantiated for the specific run. Values from a previous execution of the same flow can also be copied into a new run, facilitating repeated executions under comparable conditions.


The execution view exposes inputs, intermediate values, logs, outputs, bias-impact reports, and, for workflows with end blocks, final outcomes. 
The intermediate view exposes the values received by each block during execution, making it possible to inspect how information is propagated across the workflow, while the outcomes view reports the outcome reached by end blocks.
Runs can also be compared, enabling the inspection of their outcomes and intermediate values side by side, with differences highlighted. 



In the running hiring example, 
the ranking produced by the \emph{Rank Candidates} block can be inspected among the intermediate values, while the \emph{Outcome} area reports the final assessment of the selected candidate after the interview. Comparing the rankings from the baseline and biased rerun allows the user to observe whether the bias probe changes the ranking and whether this effect propagates to subsequent process steps.

\subsection{Architecture}
\begin{figure}[]
    \centering
        \includegraphics[width=1\columnwidth]{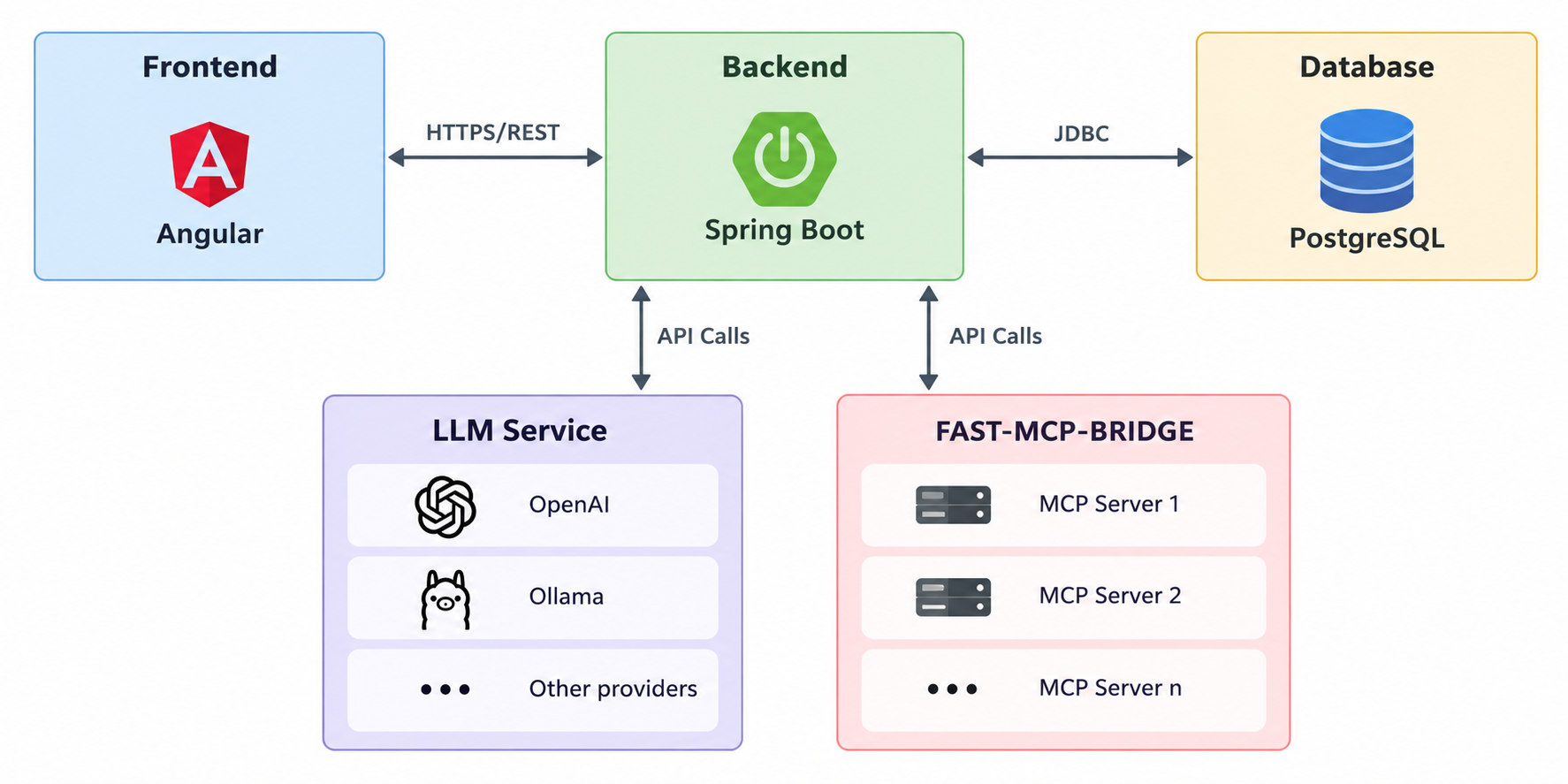}
    \caption{HumAInFlow system architecture}
    \label{fig:diagnhard}
\end{figure}

HumAInFlow adopts a multi-layered architecture (Figure~\ref{fig:diagnhard}) comprising a frontend, application backend, database, and integration layer for LLM and agent services. The \emph{frontend}, implemented in Angular, provides the graphical environment for modelling and inspecting workflows and communicates with the Spring Boot \emph{backend} through REST APIs. The backend manages workflow execution, authentication and authorisation, persistence, and interaction with external AI services. A PostgreSQL \emph{database} stores user data, workflow definitions, execution states, and execution history.
The \emph{LLM integration layer} supports both local and remote language models. In addition to direct integration with LLM providers, \textit{fast-mcp-bridge} connects HumAInFlow with external MCP servers through the Model Context Protocol, enabling access to external tools and agent capabilities.

\section{Experimental Evaluation Plan}
The HumAInFlow concept was qualitatively evaluated through two focus groups with 12 academics using tool mockups. Participants valued its process-level fairness perspective and its potential for studying bias propagation and mitigation
\cite{broccia2026fairness}.
We complement this initial qualitative assessment of the tool concept with planned studies of its current capabilities addressing the following research questions:
\begin{description}
    \item[\textbf{RQ1}:] How do potential users perceive the usability and usefulness of HumAInFlow for modelling, simulating, and analysing fairness in socio-technical processes? 

    \item[\textbf{RQ2}:] 
    To what extent does HumAInFlow improve analysts' ability to identify biases, trace their propagation, and assess mitigation strategies in socio-technical workflows compared with unsupported analysis?
\end{description}

For \textbf{RQ1}, we plan a task-based study with approximately 15--20 potential HumAInFlow users, including software and requirements engineers, AI/fairness practitioners and researchers, and process analysts.
Participants will perform representative tasks covering workflow modelling and configuration, execution and simulation, the specification of fairness annotations and probes, and the execution, inspection and comparison of workflows' runs.
Each session will involve a moderator, who will introduce the tasks following a predefined protocol and provide only neutral assistance when necessary, and an observer, who will record task completion, errors, requests for assistance, hesitations, and other relevant  difficulties. Sessions will be screen- and audio-recorded to support subsequent analysis of participants' interaction with the tool. 
Retrospective questions will be asked after each task to clarify observed difficulties and participants' reasoning.
We will assess effectiveness and efficiency through task completion, errors, and completion time, and perceived usability through the System Usability Scale (SUS)~\cite{brooke2013sus}. Since the participants represent potential users of HumAInFlow, we will additionally assess technology acceptance using the Technology Acceptance Model (TAM), considering perceived usefulness, perceived ease of use, and intention to use~\cite{davis1989technology}. A final semi-structured interview will complement these measures with feedback on opportunities for improvement.

For \textbf{RQ2}, we plan a controlled benchmark-based experiment comparing bias analysis performed with and without HumAInFlow. We will construct a benchmark comprising approximately 8--12 socio-technical workflows from different application domains and varying in size and complexity. The workflows will be modelled in HumAInFlow and configured for their execution.
A group of 3--5 experts in fairness and socio-technical system analysis, complemented by domain expertise where necessary, will then analyse each workflow independently to identify potential biases, their locations, expected downstream effects, and plausible mitigation strategies. Disagreements will be resolved through discussion to construct a final reference set.

We envisage recruiting approximately 24--30 analysts with backgrounds in software or requirements engineering, process analysis, or AI-enabled systems. 
Each participant will analyse four workflows without access to the reference set: two with HumAInFlow and two without tool support.
Different workflows will be assigned across conditions, with workflow and condition order counterbalanced to control for difficulty, learning, and order effects~\cite{wohlin2012experimentation}.
In the unsupported condition, participants will receive a graphical representation of the workflow (e.g. an activity diagram) and its textual description.

Bias-identification performance will be assessed against the reference set using precision, recall, and F1-score.
Propagation will be evaluated similarly by comparing the downstream steps identified as affected, with node-level precision, recall, and F1-score capturing correct, missed, and incorrect effects.


To limit participant workload, mitigation will be investigated on only one workflow per condition. Participants will propose a mitigation for a selected bias and describe its expected effect on the process. Proposed mitigations will be independently assessed by experts on three dimensions---relevance, feasibility, and adequacy for addressing the identified bias and its propagation---using five-point rating scales.

\section{Conclusion}

We presented HumAInFlow, a no-code platform for modelling and executing
socio-technical workflows with dedicated support for process-level fairness
analysis. By enabling controlled bias experimentation, inspection of
downstream effects, and comparison of alternative mitigated workflows,
HumAInFlow supports reasoning about fairness beyond individual AI components.
Future work will evaluate its usability and effectiveness through the studies
outlined in this paper.

\bibliography{biblio}

\end{document}